\documentclass[aps,pra,reprint,superscriptaddress,amsmath,amssymb,floatfix,showkeys]{revtex4-2}

\usepackage[T1]{fontenc}
\usepackage[utf8]{inputenc}
\usepackage{lmodern}
\usepackage{microtype}
\usepackage{graphicx}
\usepackage{xcolor}
\definecolor{apsblue}{RGB}{46,48,146}
\usepackage[colorlinks=true,linkcolor=apsblue,citecolor=apsblue,urlcolor=apsblue]{hyperref}

\newcommand{\ec}{e_{\mathrm{clean}}}
\newcommand{\ep}{e_{p}}
\newcommand{\esv}{e_{\mathrm{sv}}}
\newcommand{\dQ}{\delta_{Q}}
\newcommand{\Eg}{E_{\mathrm{gs}}}
\newcommand{\EQ}{E_{Q}}
\newcommand{\Zonly}{\text{Z-only}}
\newcommand{\Ssv}{S_{\mathrm{sv}}}
\newcommand{\PZ}{P_{Z}}

\begin{document}

\title{Channel Trade-offs and Hardware Boundaries in Symmetry-Breaking Variational Quantum Eigensolvers}

\author{Longhui Shen}
\affiliation{Basic Science Department, Wuchang Shouyi College, Wuhan 430064, China}

\author{Xudong Zhang}
\affiliation{Department of Physics, Wuhan University of Technology, Wuhan 430070, China}

\author{Bin Guo}
\email{binguo@whut.edu.cn}
\affiliation{Department of Physics, Wuhan University of Technology, Wuhan 430070, China}

\date{\today}

\begin{abstract}
Enforcing continuous $\mathrm{U}(1)$ magnetization conservation in variational quantum eigensolvers traps trial states above a reachability deficit $\dQ$ whenever the target ground state mixes magnetization sectors. Opening a $\mathbb{Z}_2$-parity-conserving pair-flip channel ($G_-$) removes this barrier while preserving parity postselection, yet hardware accuracy is governed not by minimizing the symmetry-breaking amplitude $\varepsilon$, but by the variational burden shifted onto the conserving Ising channel ($R_{zz}$) and by correlated two-qubit faults. For power-law pairing spin chains, we anchor $\dQ=0$ to the all-to-all collective-spin singlet manifold, derive an exact parity-acceptance law under correlated two-qubit noise from Pauli commutation counting, and apply reverse-mode adjoint perturbation theory to isolate the parity-transparent faults that limit mitigation. In noiseless pretraining, warm-started continuation traps circuits in a large-angle Ising regime with elevated depolarizing cost, whereas independent narrow initialization trades active $G_-$ rotations for smaller Ising angles and lowers noisy error. Under direct noisy optimization, clamping $G_-$ consistently hurts accuracy from narrow starts, whereas leaving $G_-$ free and projecting only the Ising angles rescues wide random initializations. Across circuit topologies, correlated two-qubit faults narrow the low-noise advantage of nonlocal links; under $T_2$-limited parallel depth, pairwise scheduling favors nearest-neighbor circuits at elevated dephasing, while collective Ising execution allows constant-depth nonlocal-Ising layouts to prevail.
\end{abstract}


\maketitle

\section{Introduction}
\label{sec:intro}

Variational quantum eigensolvers (VQEs) approximate interacting many-body ground states by minimizing an energy expectation value over a parameterized quantum circuit~\cite{Peruzzo2014,McClean2016,Wecker2015,Cerezo2021}, with proof-of-principle demonstrations on superconducting processors~\cite{OMalley2016,Kandala2017,Quantum2020} and trapped-ion processors~\cite{Hempel2018} alongside related hybrid protocols such as the quantum approximate optimization algorithm~\cite{Farhi2014}. Random initialization can lead to gradient concentration in unstructured circuits~\cite{McClean2018}. Under local Pauli noise, gradients can also decay exponentially with the number of qubits when the circuit depth grows linearly with system size~\cite{Wang2021}. Symmetry-preserving ans\"atze are widely used to confine variational trajectories to a fixed charge sector~\cite{Gard2020,Barkoutsos2018,Barron2021} or paired with adaptive operator pools~\cite{Grimsley2019,Tang2021}, shrinking the active dynamical Lie algebra~\cite{Meyer2023,Larocca2022,Ragone2024}. Whenever the target ground state spreads across magnetization sectors, however, strict symmetry preservation turns from an asset into an algebraic bottleneck~\cite{Gard2020}. In spin chains with anisotropic pairing ($\eta\neq 0$) at finite interaction decay $\alpha_H>0$, neighboring magnetization sectors hybridize while global $\mathbb{Z}_2$ parity $\PZ$ remains exact, trapping any strictly $\mathrm{U}(1)$-equivariant ansatz ($\varepsilon=0$) above a structural reachability deficit $\dQ$.

Bridging such sector barriers while retaining symmetry-based error mitigation has motivated symmetry-breaking variational generators~\cite{Choquette2021}, symmetry-projected trial states~\cite{Yen2019,Lacroix2020}, and studies of noise-induced equivariance loss~\cite{Tueysuez2024}. Opening a bounded pair-flip channel $G_-$ ($|\theta_-|\le\varepsilon$) inside the $\PZ$-invariant subspace removes the fixed-magnetization obstruction without forfeiting parity postselection~\cite{BonetMonroig2018,McArdle2019,Sagastizabal2019,Cai2023}. Yet hardware performance depends sensitively on how parameter landscapes, circuit connectivity, and physical fault structures interact~\cite{Fontana2021,Ito2023,Long2024,Marshall2020,Xue2021,Du2022,DePalma2023}. This marks a clean departure from our companion study of $\mathrm{SU}(2)$-symmetric Heisenberg rings~\cite{Shen2026}, where the ground state resides entirely inside one magnetization sector and $G_-$ acts merely as a superfluous transverse catalyst to be eliminated. Once the ground state mixes sectors, $G_-$ becomes indispensable, raising a direct physical question: does minimizing noisy error require pinching the symmetry-breaking budget $\varepsilon$ to the smallest threshold that closes $\dQ$, or does hardware vulnerability originate elsewhere in the circuit?

Motivated by trapped-ion simulators with tunable power-law spin interactions~\cite{Porras2004,Kim2009,Jurcevic2014,Kokail2019,Monroe2021,Joshi2022,Defenu2023}, we address this question by uniting noiseless pretraining, closed-loop noisy optimization, and architectural connectivity scaling within a channel-resolved perturbative framework. Moving beyond single-qubit error models, we incorporate gate-error asymmetry ($p_{2q}>p_{1q}$), correlated two-qubit depolarizing faults, and $T_2$-limited parallel execution depth. Our central finding is that hardware accuracy is controlled not by keeping $\varepsilon$ small, but by how variational effort is divided between the breaking channel $G_-$ and the conserving Ising channel $R_{zz}$, together with the structure of two-qubit faults. Three physical consequences follow. First, noiseless pretraining exhibits channel substitution: restricting $G_-$ along a warm-started continuation path pushes variational weight into large-angle $R_{zz}$ rotations that amplify depolarizing damage, whereas independent narrow initialization lets $G_-$ absorb that burden and lowers noisy error at larger breaking budgets. Second, direct noisy optimization confirms that resilience depends on controlling the $R_{zz}$ basin rather than clamping $G_-$: hard boxes on $G_-$ degrade accuracy from narrow starts, while leaving $G_-$ unconstrained and projecting only $R_{zz}$ strongly resets wide random initializations and guides convergence into a compact-Ising regime. Third, the payoff of nonlocal connectivity is constrained simultaneously by approaching the collective-spin singlet limit as $\alpha_H\to 0$, by parity-transparent two-qubit faults that bypass postselection, and by whether Ising layers execute sequentially or collectively.

The paper follows this causal progression. Section~\ref{sec:framework} introduces the power-law pairing spin chain, links the vanishing of $\dQ$ to the $\alpha_H=0$ collective-spin singlet manifold, and derives the parity-verified noise response under correlated two-qubit Pauli faults. Section~\ref{sec:stageC} uncovers path-dependent branch splitting and channel substitution during noiseless pretraining, and Sec.~\ref{sec:stageD} tests how closed-loop noisy optimization reshapes regularization requirements across narrow and wide starts. Section~\ref{sec:stageE} then maps the resulting architectural crossover boundaries across error rate, fault exposure, and $T_2$-limited parallel depth, before Sec.~\ref{sec:discussion} synthesizes the hardware-algorithm co-design picture.

\section{Physical Model and Parity-Verified Noise Response}
\label{sec:framework}

\subsection{Power-law pairing chain and collective-spin singlet limit}
\label{sec:model}

We consider a one-dimensional open chain of $N$ spins governed by the anisotropic power-law Hamiltonian
\begin{align}
H ={}& \sum_{j<k}\frac{1}{|j-k|^{\alpha_H}}
\bigl[X_jX_k+Y_jY_k+\Delta_z Z_jZ_k \nonumber\\
&+\eta(X_jX_k-Y_jY_k)\bigr],
\label{eq:H}
\end{align}
with baseline parameters $\Delta_z=0.5$ and $\eta=0.8$, holding $\alpha_H=1.5$ in Secs.~\ref{sec:stageC} and~\ref{sec:stageD} and sweeping $\alpha_H\in\{0.5,1.0,1.5\}$ in Sec.~\ref{sec:stageE}. While the XXZ terms conserve total longitudinal magnetization $S^z_{\mathrm{tot}}=\tfrac12\sum_j Z_j$, the pairing anisotropy ($\eta\neq 0$) couples sectors separated by $\Delta S^z_{\mathrm{tot}}=\pm 2$ while strictly conserving global $\mathbb{Z}_2$ parity $\PZ=\prod_j Z_j$.

Starting from the $S^z_{\mathrm{tot}}=0$ N\'eel state $|\psi_0\rangle=|0101\ldots\rangle$ of parity $p_0=(-1)^{N/2}$, we build a layered variational circuit from two-qubit exchange and pair-flip generators,
\begin{equation}
G_{\pm,jk}=\tfrac12\left(X_jX_k\pm Y_jY_k\right),\label{eq:Gpm}
\end{equation}
interleaved with single-qubit phase gates $R_z(\zeta_j)=e^{-i\zeta_j Z_j/2}$ and diagonal Ising couplings $R_{zz}(\gamma_{jk})=e^{-i\gamma_{jk}Z_jZ_k/2}$. Each layer $\ell\in\{1,\dots,L\}$ applies unshared parameters in the order $G_+\to R_z\to G_-\to R_{zz}$:
\begin{align}
U_\ell={}&e^{-i\sum_{j<k}\gamma_{jk}^{(\ell)}Z_jZ_k/2}
\prod_{\langle j,k\rangle}e^{-i\theta_{-,jk}^{(\ell)}G_{-,jk}} \nonumber\\
&\times\prod_j e^{-i\zeta_j^{(\ell)} Z_j/2}
\prod_{\langle j,k\rangle}e^{-i\theta_{+,jk}^{(\ell)}G_{+,jk}},
\label{eq:layer}
\end{align}
using bricklayer scheduling on nearest-neighbor bonds, distance-stratified optimal edge coloring on finite-range Ising blocks, and round-robin coloring on all-to-all blocks, as detailed in Appendix~\ref{app:gates}. The $R_z$ layer breaks global spin-flip symmetry $P_X=\prod_j X_j$, allowing the circuit to redistribute the equal-weight $P_X=\pm 1$ components inherited from the N\'eel state.

\begin{figure*}[t]
\centering
\includegraphics[width=0.96\textwidth]{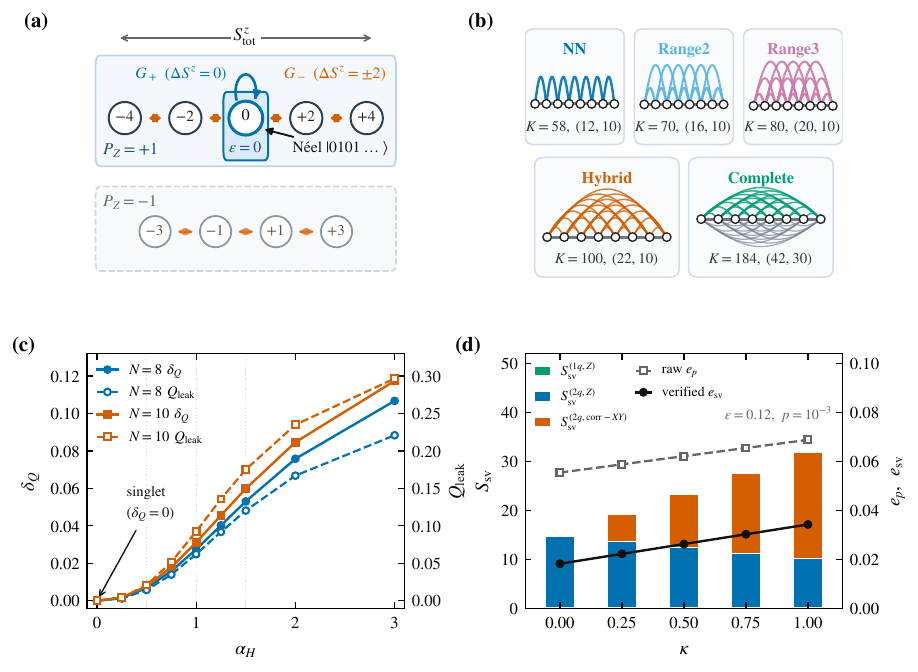}
\caption{\label{fig:framework}Symmetry structure, many-body reachability deficit, and parity-transparent two-qubit faults. (a)~Magnetization-sector transitions of $G_+$ ($\Delta S^z=0$) and $G_-$ ($\Delta S^z=\pm 2$) within the $\PZ=+1$ and $\PZ=-1$ parity manifolds (shown for $N=8$, where $p_0=(-1)^{N/2}=+1$ assigns even $S^z_{\mathrm{tot}}$ sectors to $\PZ=+1$; for $N=10$ the parity signs invert); the highlighted $\varepsilon=0$ box marks the strictly $\mathrm{U}(1)$-equivariant subspace, while $R_z$ and $R_{zz}$ apply diagonal phases within each $S^z_{\mathrm{tot}}$ sector. (b)~Connectivity graphs of the five architectures at $N=8, L=2$, showing $R_{zz}$ links in color above the spin chain and $G_\pm$ links in gray along the chain spine (plus lower arcs in Complete), labeled by total gate count $K$ and scheduled parallel depths $(D_{\mathrm{pair}}, D_{\mathrm{global}})$. (c)~Exact structural reachability deficit $\dQ$ (solid, left axis) and ground-state magnetization-sector leakage $Q_{\mathrm{leak}}=1-P(0)$ (dashed, right axis) versus $\alpha_H$ for $N=8$ and $N=10$ ($\Delta_z=0.5, \eta=0.8$), anchored at the collective-spin singlet manifold ($\alpha_H=0$). (d)~First-order verified susceptibility $\Ssv$ decomposed into $S_{\mathrm{sv}}^{(1q,Z)}$, $S_{\mathrm{sv}}^{(2q,Z)}$, and the parity-transparent double-transverse channel $S_{\mathrm{sv}}^{(2q,\mathrm{corr-}XY)}$ (left axis), alongside raw $e_p$ and verified $e_{\mathrm{sv}}$ (right axis, $10$-seed medians), versus channel mixing weight $\kappa$ for \emph{cold matched} ($N=8, L=3$ Hybrid, $\varepsilon=0.12, p=10^{-3}$).}
\end{figure*}

As illustrated in Fig.~\ref{fig:framework}(a), $G_+$, $R_z$, and $R_{zz}$ preserve magnetization whereas $G_-$ drives $\Delta S^z_{\mathrm{tot}}=\pm 2$ transitions inside the target parity manifold. Symmetry breaking is controlled by the uniform amplitude bound $|\theta_{-,jk}^{(\ell)}|\le\varepsilon$, leaving the conserving gates unconstrained unless stated otherwise. To examine connectivity scaling, we compare the five circuit graphs shown in Fig.~\ref{fig:framework}(b): nearest-neighbor (NN), Range2 and Range3 (extending $R_{zz}$ to graph distances two and three while keeping $G_\pm$ nearest-neighbor), Hybrid (all-to-all $R_{zz}$ with nearest-neighbor $G_\pm$), and Complete (all two-qubit blocks all-to-all).

When $\varepsilon=0$, every variational state stays inside the $S^z_{\mathrm{tot}}=0$ subspace $\mathcal{H}_Q$ defined by projector $\Pi_Q$. Letting $\EQ$ be the lowest energy within $\mathcal{H}_Q$ and $\Eg$ the unrestricted ground-state energy, any strictly $\mathrm{U}(1)$-equivariant circuit obeys
\begin{align}
E_{\mathrm{clean}}(\varepsilon=0)&\ge \EQ\ge \Eg \nonumber\\
&\implies \ec(0)\ge\dQ\equiv\frac{\EQ-\Eg}{|\Eg|},
\label{eq:deltaQ}
\end{align}
where $\ec=(E_{\mathrm{clean}}-\Eg)/|\Eg|$ is the normalized noiseless error (shown as dimensionless fractions in figures and quoted as percentages or percentage points in text and tables).

Exact diagonalization reveals a simple many-body origin for the strong $\alpha_H$ dependence of $\dQ$. In the all-to-all collective-spin limit $\alpha_H=0$, Eq.~\eqref{eq:H} collapses onto the total spin $\mathbf{S}_{\mathrm{tot}}=\tfrac12\sum_j\boldsymbol{\sigma}_j$:
\begin{align}
H(\alpha_H=0)={}&2\bigl[(1+\eta)S_x^2+(1-\eta)S_y^2+\Delta_z S_z^2\bigr]\nonumber\\
&-\frac{N}{2}(2+\Delta_z).
\label{eq:alpha0}
\end{align}

Because all three prefactors are strictly positive at our operating point, the ground-state manifold for even $N$ is the $C_{N/2}$-fold degenerate total-spin singlet subspace ($\mathbf{S}_{\mathrm{tot}}|\psi_{\mathrm{gs}}\rangle=0$, where $C_{N/2}$ is the Catalan number). Every singlet has zero total magnetization, so the global ground state lies completely inside $\mathcal{H}_Q$ and $\dQ$ vanishes identically even though $[H, S^z_{\mathrm{tot}}]\neq 0$. As shown in Fig.~\ref{fig:framework}(c), turning on spatial decay ($\alpha_H>0$) breaks collective-spin conservation and expels ground-state weight out of $S^z_{\mathrm{tot}}=0$, placing over $99\%$ of the leaked weight $Q_{\mathrm{leak}}=1-P(0)$ into the $|m|=2$ pairing sectors. As a result, $\dQ$ swells nearly eightfold between $\alpha_H=0.5$ and $\alpha_H=1.5$ (from $0.684\%$ to $5.303\%$ at $N=8$, with a parallel rise from $0.769\%$ to $5.984\%$ at $N=10$). Longer-range interactions therefore suppress magnetization fluctuations toward the singlet limit, an effect that narrows the coherent advantage available to nonlocal circuits in Sec.~\ref{sec:stageE}.

\subsection{Correlated two-qubit Pauli faults and parity verification}
\label{sec:parity}

Opening $G_-$ removes the fixed-magnetization obstruction of Eq.~\eqref{eq:deltaQ}, exposing the circuit to hardware noise. As an analytical baseline, we adopt the gate-local independent single-qubit Pauli channel~\cite{Wallman2016,Puri2020,Claes2023,Marshall2020}: after each gate $g$ acting on $m_g\in\{1,2\}$ active qubits $A_g$,
\begin{align}
\mathcal{N}_g^{\mathrm{1q}}(\rho)={}&(1-p)\rho\nonumber\\
&+\frac{p}{m_g}\sum_{q\in A_g}\sum_{Q\in\{X,Y,Z\}}w_Q\,Q_q\rho Q_q,
\label{eq:noise}
\end{align}
contrasting isotropic depolarizing noise ($w_X=w_Y=w_Z=1/3$) with pure dephasing ($\Zonly$, $w_Z=1$). Noise degradation is tracked through the noisy energy error $\ep=(E_{\mathrm{noisy}}(p)-\Eg)/|\Eg|$, the extensive first-order susceptibility $S=\partial_p E_{\mathrm{noisy}}|_{p=0}/|\Eg|$, and the intensive per-gate susceptibility $F=\partial_p E_{\mathrm{noisy}}|_{p=0}/(K|E_{\mathrm{clean}}|)$.

Because every gate in Eq.~\eqref{eq:layer} commutes with $\PZ$, parity postselection~\cite{BonetMonroig2018,McArdle2019,Sagastizabal2019,Cai2023,Cai2021} projects the noisy output $\rho_p$ onto $\Pi_P=(\mathbb{I}+p_0\PZ)/2$, giving verified energy $E_{\mathrm{sv}}(p)=\mathrm{Tr}(\Pi_P H\Pi_P\rho_p)/A(p)$ with acceptance $A(p)=\mathrm{Tr}(\Pi_P\rho_p)$. Under the uniform single-qubit channel of Eq.~\eqref{eq:noise} (Ideal-1q), every transverse fault flips $\PZ$, yielding exact acceptance $A_{\mathrm{1q}}(p)=\frac{1}{2}[1+(1-4p/3)^K]$ and canceling the norm loss of rejected trajectories at first order so that only longitudinal phase errors survive:
\begin{equation}
\Ssv^{\mathrm{1q}}(\mathrm{dep})=\frac{1}{3}S_Z.
\label{eq:Ssv_1q}
\end{equation}

Physical processors depart from this idealized picture in two key respects: two-qubit gates are far noisier than single-qubit rotations, and correlated two-qubit faults can flip parity twice and slip past postselection. We therefore examine three extensions alongside Ideal-1q: an asymmetric single-qubit channel (Asym-1q) that reduces single-qubit $R_z$ noise to $p_{1q}=rp$ ($r=0.1$) relative to two-qubit gates ($p_{2q}=p$); a $15$-Pauli correlated two-qubit depolarizing channel (Corr-2q) that retains $p_{1q}=rp$ on $R_z$ gates while applying
\begin{align}
\mathcal{N}_{2q}(\rho)={}&(1-p)\rho\nonumber\\
&+\frac{p}{15}\sum_{P\in\{I,X,Y,Z\}^{\otimes 2}\setminus\{II\}} P\rho P,
\label{eq:noise_2q}
\end{align}
to every two-qubit gate; and a linear blend (Blend-2q) interpolating on two-qubit gates between Asym-1q ($\kappa=0$) and Corr-2q ($\kappa=1$).

Classifying the $15$ nontrivial two-qubit Paulis by commutation with $\PZ$ immediately extends parity verification into the correlated regime. Eight single-transverse or mixed faults anticommute with $\PZ$ and are rejected, whereas three diagonal faults ($\{IZ,ZI,ZZ\}$) and four double-transverse faults ($\{XX,XY,YX,YY\}$) commute with $\PZ$ and pass undetected. For a circuit with $K_{1q}$ single-qubit and $K_{2q}$ two-qubit gates, the exact all-order acceptance is
\begin{equation}
A_{2q}(p)=\frac{1}{2}\left[1+\left(1-\frac{4rp}{3}\right)^{K_{1q}}\left(1-\frac{16p}{15}\right)^{K_{2q}}\right],
\label{eq:A_2q}
\end{equation}
which matches exact density-matrix simulations to within $1.6\times 10^{-14}$, as verified in Appendix~\ref{app:supp}. Differentiating $E_{\mathrm{sv}}(p)$ at $p=0$ resolves the verified susceptibility into three adjoint fault channels:
\begin{align}
\Ssv^{\mathrm{2q}} ={}& \underbrace{\frac{r}{3|\Eg|}\sum_{g\in 1q}\Delta E_g(Z)}_{S_{\mathrm{sv}}^{(1q,Z)}} \nonumber\\
&+ \underbrace{\frac{1}{15|\Eg|}\sum_{g\in 2q}\sum_{P\in\{IZ,ZI,ZZ\}}\Delta E_g(P)}_{S_{\mathrm{sv}}^{(2q,Z)}} \nonumber\\
&+ \underbrace{\frac{1}{15|\Eg|}\sum_{g\in 2q}\sum_{P\in\{XX,XY,YX,YY\}}\Delta E_g(P)}_{S_{\mathrm{sv}}^{(2q,\mathrm{corr-}XY)}},
\label{eq:Ssv_2q}
\end{align}
where $|\psi_g\rangle=U_{1:g}|\psi_0\rangle$ is the state after gate $g$ and $\Delta E_g(P)=\langle\psi_g|P\tilde{H}_g P|\psi_g\rangle-E_{\mathrm{clean}}$ evaluates the energy shift of fault $P$ via the backward-propagated Hamiltonian $\tilde{H}_g=U_{g+1:K}^\dagger H U_{g+1:K}$ in a single reverse-mode sweep. As shown by the Blend-2q scan in Fig.~\ref{fig:framework}(d), these parity-transparent double-transverse faults rapidly dominate mitigation performance: turning $\kappa$ from $0$ to $1$ raises their share to roughly two-thirds ($67.6\%$) of $\Ssv$, nearly doubling the verified error ($1.82\%\to 3.42\%$) and cutting postselection's suppression factor from $3.05\times$ to $2.01\times$. One possible extension is to combine parity verification with noise extrapolation~\cite{Cai2021a} to estimate the residual energy bias from faults that preserve parity. Knowing that $G_-$ is necessary at $\alpha_H>0$ while two-qubit transverse faults dominate hardware loss, we next ask whether keeping the symmetry-breaking budget $\varepsilon$ near its minimal coherent threshold actually yields the most noise-resilient circuit.

\section{Channel Substitution in Noiseless Pretraining}
\label{sec:stageC}

Once $\varepsilon>0$ lifts the magnetization barrier, the nonconvex variational landscape admits multiple low-energy solutions whose converged parameters depend strongly on optimization history~\cite{Grant2019,Skolik2021,Zhou2020,Harwood2022,Zunkovic2026}. To probe how trajectory history translates into hardware resilience, we pretrain the $N=8, L=3$ Hybrid circuit ($K=150, \alpha_H=1.5$) across a $12$-point grid of breaking budgets $\varepsilon\in[0,\pi/2]$ under the three protocols detailed in Appendix~\ref{app:numerics}. Both \emph{continuation} and \emph{cold matched} begin from identical narrow-initialized $\varepsilon=0$ solutions: \emph{continuation} sweeps monotonically upward in $\varepsilon$ by warm-starting from each preceding solution, whereas \emph{cold matched} restarts independently from narrow initial angles at every $\varepsilon>0$. For contrast, \emph{cold wide} draws unconstrained angles broadly across $[-\pi,\pi]$ at each budget.

\begin{table*}[t]
\caption{\label{tab:stageC}Unified noiseless pretraining and noise response for the $N=8, L=3$ Hybrid circuit ($K=150, \alpha_H=1.5$) across $10$ seeds along the $12$-point monotone sweep; selected budgets are shown here and all $12$ points appear in Fig.~\ref{fig:stageC}. Entries report seed medians of noiseless error $\ec$, deficit recovery $R_\delta=1-\ec/\dQ$, seed counts achieving $R_\delta\ge 99.6\%$, $\mathrm{RMS}\ \gamma_{zz}$, Ideal-1q susceptibilities ($S_{\mathrm{dep}}, S_Z$) and noisy errors ($e_p^{\mathrm{dep}}, e_p^Z$), plus Corr-2q raw and parity-verified errors ($e_p^{\mathrm{2q}}, e_{\mathrm{sv}}^{\mathrm{2q}}$) at $p=10^{-3}$. At $\varepsilon=0$, $R_\delta<0$ reflects the small finite-depth residual above $\dQ=5.303\%$.}
\small
\begin{ruledtabular}
\begin{tabular}{llcccccccccc}
Protocol & $\varepsilon$ & $\ec$ & $R_\delta$ & Seeds & $\mathrm{RMS}\ \gamma_{zz}$ & $S_{\mathrm{dep}}$ & $S_Z$ & $e_p^{\mathrm{dep}}$ & $e_p^Z$ & $e_p^{\mathrm{2q}}$ & $e_{\mathrm{sv}}^{\mathrm{2q}}$\\
 & & (\%) & (\%) & & (rad) & & & (\%) & (\%) & (\%) & (\%)\\
\colrule
Cont.\ / Cold matched & 0 & 5.333 & $-0.57$ & 0/10 & 0.451 & 66.6 & 43.4 & 11.71 & 9.53 & 12.01 & 8.53\\
Cold wide & 0 & 5.318 & $-0.28$ & 0/10 & 1.871 & 99.4 & 51.1 & 14.73 & 10.25 & 14.29 & 9.03\\
\hline
Continuation & 0.06 & 0.3556 & 93.30 & 0/10 & 0.995 & 95.4 & 58.1 & 9.35 & 6.06 & 8.90 & 3.99\\
 & 0.08 & 0.0873 & 98.35 & 1/10 & 1.043 & 95.2 & 61.2 & 9.10 & 6.09 & 8.73 & 3.84\\
 & 0.10 & 0.0288 & 99.46 & 5/10 & 1.055 & 94.8 & 61.9 & 9.03 & 6.04 & 8.67 & 3.81\\
 & 0.12 & 0.0112 & 99.79 & 6/10 & 1.074 & 95.0 & 61.7 & 9.02 & 6.00 & 8.60 & 3.79\\
 & 0.24 & 0.0051 & 99.90 & 9/10 & 1.083 & 92.6 & 59.2 & 8.79 & 5.71 & 8.43 & 3.79\\
 & 0.40 & 0.0026 & 99.95 & 10/10 & 1.080 & 91.8 & 59.7 & 8.71 & 5.75 & 8.36 & 3.79\\
 & 0.60 & 0.0018 & 99.97 & 10/10 & 1.087 & 90.4 & 59.5 & 8.59 & 5.75 & 8.30 & 3.79\\
 & $\pi/2$ & 0.0012 & 99.98 & 10/10 & 1.098 & 90.5 & 59.5 & 8.60 & 5.74 & 8.30 & 3.78\\
\hline
Cold matched & 0.06 & 0.4901 & 90.76 & 0/10 & 0.815 & 69.8 & 52.6 & 7.15 & 5.59 & 7.51 & 3.92\\
 & 0.12 & 0.0692 & 98.70 & 3/10 & 0.683 & 65.8 & 51.5 & 6.43 & 5.07 & 6.88 & 3.42\\
 & 0.24 & 0.0221 & 99.58 & 5/10 & 0.488 & 62.7 & 49.6 & 6.09 & 4.82 & 6.59 & 3.26\\
 & 0.40 & 0.0183 & 99.65 & 6/10 & 0.474 & 58.6 & 48.0 & 5.70 & 4.68 & 6.27 & 3.18\\
 & 0.60 & 0.0135 & 99.75 & 7/10 & 0.435 & 61.4 & 49.3 & 5.95 & 4.79 & 6.47 & 3.22\\
 & $\pi/2$ & 0.0159 & 99.70 & 6/10 & 0.506 & 61.8 & 47.4 & 5.97 & 4.62 & 6.44 & 3.14\\
\hline
Cold wide & 0.06 & 0.6416 & 87.90 & 0/10 & 1.903 & 105.6 & 57.3 & 10.63 & 6.00 & 9.81 & 4.30\\
 & 0.12 & 0.2524 & 95.24 & 0/10 & 1.876 & 106.7 & 55.1 & 10.17 & 5.55 & 9.47 & 3.99\\
 & 0.24 & 0.1101 & 97.92 & 1/10 & 1.910 & 111.4 & 49.2 & 10.60 & 4.87 & 9.68 & 3.70\\
 & 0.40 & 0.0758 & 98.57 & 0/10 & 1.896 & 115.8 & 53.9 & 11.09 & 5.25 & 10.02 & 3.97\\
 & 0.60 & 0.1681 & 96.83 & 1/10 & 1.960 & 108.1 & 56.7 & 10.48 & 5.60 & 9.74 & 3.93\\
 & $\pi/2$ & 0.1085 & 97.95 & 0/10 & 1.926 & 106.6 & 59.8 & 10.46 & 6.06 & 9.82 & 4.27\\
\end{tabular}
\end{ruledtabular}
\end{table*}

\begin{figure*}[t]
\centering
\includegraphics[width=0.96\textwidth]{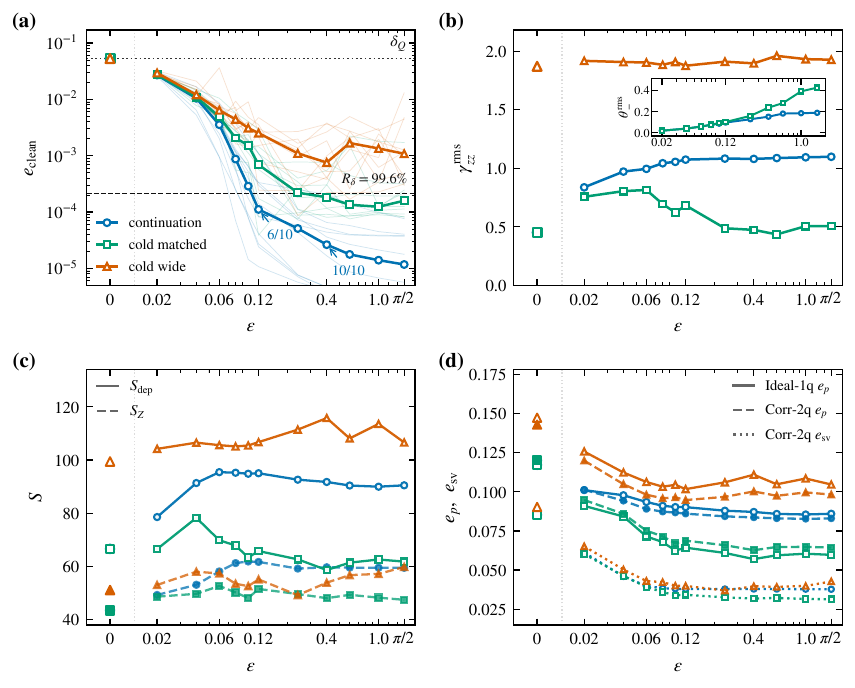}
\caption{\label{fig:stageC}Unified $12$-point noiseless pretraining sweep and path-dependent $(G_-, R_{zz})$ branch splitting ($N=8, L=3$ Hybrid, $\alpha_H=1.5$, $10$ seeds). Every panel places $\varepsilon=0$ to the left of the dotted divider alongside the logarithmic $\varepsilon\in[0.02, \pi/2]$ range. (a)~Noiseless error $\ec$ (thick lines: seed medians; faint lines: individual seeds) relative to $\dQ$ (dotted) and $R_\delta=99.6\%$ (dashed). (b)~Branch splitting in the root-mean-square Ising angle $\gamma_{zz}^{\mathrm{rms}}$ (in rad) across protocols; the inset compares the root-mean-square pair-flip angle $\theta_-^{\mathrm{rms}}$ (in rad) between \emph{continuation} and \emph{cold matched} using the same colors and markers as panel~(a), revealing channel substitution. (c)~First-order susceptibilities $S_{\mathrm{dep}}$ (solid) and $S_Z$ (dashed) under Eq.~\eqref{eq:noise}. (d)~Deployed noisy errors at $p=10^{-3}$ under Ideal-1q depolarizing ($e_p$, solid) and Corr-2q correlated two-qubit depolarizing noise (raw $e_p$, dashed; parity-verified $\esv$, dotted).}
\end{figure*}

Judged purely by the noiseless convergence trends in Fig.~\ref{fig:stageC}(a) and Table~\ref{tab:stageC}, warm-started continuation looks decisively superior. Measuring progress by the deficit recovery fraction $R_\delta=1-\ec/\dQ$, \emph{continuation} clears the $99.6\%$ benchmark in the ensemble median by $\varepsilon=0.12$ and recovers all $10$ seeds by $\varepsilon=0.40$, whereas \emph{cold matched} requires $\varepsilon=0.40$ to cross the same median threshold and \emph{cold wide} stalls in higher local minima across the entire sweep.

Under hardware noise, however, this ranking inverts completely. The underlying mechanism is the asymmetric way diagonal Ising rotations propagate Pauli faults~\cite{Fontana2021}. Under Heisenberg conjugation by $R_{zz}(\gamma)$, a single-qubit transverse error expands into a weight-two operator,
\begin{equation}
R_{zz}^\dagger(\gamma) X_j R_{zz}(\gamma)=\cos\gamma\, X_j-\sin\gamma\, Y_j Z_k,
\label{eq:rzz_spread}
\end{equation}
and analogously for $Y_j$, whereas a longitudinal $Z_j$ fault commutes unchanged. Equation~\eqref{eq:rzz_spread} identifies an asymmetry in fault propagation: transverse faults acquire two-qubit Pauli components of weight $\sin^2\gamma$, while longitudinal faults commute with $R_{zz}$; the resulting energy cost is governed by the state- and circuit-dependent fault responses across the trajectory.

This asymmetry is already visible at $\varepsilon=0$, where $G_-$ is completely switched off. There, \emph{cold wide} achieves essentially the same noiseless error as the narrow baseline ($\approx 5.3\%$), yet its fourfold larger Ising angles ($\mathrm{RMS}\ \gamma_{zz}=1.87$ vs $0.45\text{ rad}$) boost $S_{\mathrm{dep}}$ by $49\%$ with a much smaller relative increase in $S_Z$ ($18\%$), as recorded in Table~\ref{tab:stageC}. More revealingly, once $\varepsilon>0$, \emph{continuation} and \emph{cold matched} split onto the inequivalent $(G_-, R_{zz})$ branches shown in Fig.~\ref{fig:stageC}(b,c), despite sharing the exact same $\varepsilon=0$ starting point. When $G_-$ is tightly pinched at small budgets ($\varepsilon\le 0.06$), \emph{continuation} compensates by inflating $R_{zz}$ rotations to lower energy within the restricted manifold; warm-start memory then traps the trajectory in this large-angle Ising regime ($\mathrm{RMS}\ \gamma_{zz}\approx 1.1\text{ rad}$) all the way to $\varepsilon=\pi/2$, leaving $G_-$ angles small. Starting fresh at each budget frees \emph{cold matched} to perform \emph{channel substitution}: it expands active $G_-$ rotations, as seen in the inset of Fig.~\ref{fig:stageC}(b), and relaxes $\mathrm{RMS}\ \gamma_{zz}$ below $0.5\text{ rad}$, cutting the $R_{zz}$ depolarizing contribution $S_{\mathrm{dep}}^{(ZZ)}$ by roughly a third ($49\text{--}52$ down to $32\text{--}37$ for $\varepsilon\ge 0.12$).

As shown in Fig.~\ref{fig:stageC}(d), channel substitution turns larger symmetry breaking into a direct noise advantage. Across every raw noisy metric for $\varepsilon\ge 0.02$ and every parity-verified metric for $\varepsilon\ge 0.06$, \emph{cold matched} outperforms \emph{continuation}. At $\varepsilon=0.12$, even though its noiseless error is six times higher, \emph{cold matched} cuts Ideal-1q depolarizing error from $9.02\%$ to $6.43\%$ and Corr-2q verified error from $3.79\%$ to $3.42\%$. Relaxing the budget further to $\varepsilon=0.40$ drives raw depolarizing error to its lowest observed level ($5.70\%$ under Ideal-1q and $6.27\%$ under Corr-2q); the smaller breaking threshold that achieves median recovery under \emph{continuation} ($\varepsilon=0.12$) therefore does not identify the best deployment protocol. Because lower-noise pretraining solutions combine more active $G_-$ rotations with smaller Ising angles and reduced fault responses, we next ask how closed-loop noisy optimization alters regularization: does clamping $G_-$ ever help when the optimizer sees the noise directly, and where does restricting $R_{zz}$ remain useful?

\section{Closed-Loop Noisy Optimization and Basin Control}
\label{sec:stageD}

Training a variational circuit directly against a noisy objective couples energy minimization to noise avoidance through $\nabla_{\boldsymbol{\theta}} e_p = \nabla_{\boldsymbol{\theta}} \ec + p\nabla_{\boldsymbol{\theta}} S + \mathcal{O}(p^2)$~\cite{Sharma2020,StilckFranca2021}. To test whether explicit parameter bounds help or hinder this adaptation, we optimize the exact density-matrix error $\ep(\boldsymbol{\theta})$ at $p=10^{-3}$ with projected Adam across $8$ seeds at $N=8$ ($L=4$, $2000$ steps) and $N=10$ ($L=4$, $1500$ steps) under the Ideal-1q depolarizing and $\Zonly$ channels of Eq.~\eqref{eq:noise}, paired with the matched $p=0$ controls detailed in Appendix~\ref{app:numerics}. We examine two contrasting initializations: a narrow interior start where all groups share the identical strictly interior initial vector ($0\%$ initial boundary pinning), and a wide random start drawn from the \emph{cold wide} ensemble ($\mathrm{RMS}\ \gamma_{zz}=1.83\text{ rad}$). From narrow starts, we compare unconstrained optimization (\emph{free}) against a $G_-$-clamped box (\emph{sb only}, $|\theta_-|\le 0.12$), two boxes that additionally clamp $R_{zz}$ (\emph{sb+ZZ} at $0.35$ and $0.05$), and---at $N=8$---soft Ising regularization (\emph{soft $L_2$}), which keeps $G_-$ unconstrained while penalizing large Ising angles:
\begin{equation}
\mathcal{L}(\boldsymbol{\theta}) = \ep(\boldsymbol{\theta}) + \frac{\mu}{K_{zz}}\sum_{\ell, j<k}\bigl(\gamma_{jk}^{(\ell)}\bigr)^2,\qquad \mu=0.01,
\label{eq:l2_reg}
\end{equation}
where $K_{zz}$ is the number of $R_{zz}$ gates ($K_{zz}=112$ at $N=8,L=4$), while reporting physical unpenalized energies.

\begin{table*}[t]
\caption{\label{tab:stageD}Closed-loop direct noisy optimization benchmarks at $p=10^{-3}$ under the Ideal-1q channel of Eq.~\eqref{eq:noise} across initialization regimes, constraint types, and system sizes ($8$ seeds per configuration). Narrow-interior ensembles (Narrow~$N=8$ and Narrow~$N=10$) share strictly interior $t=0$ starts ($0\%$ initial boundary pinning); the wide-initialization ensemble (Wide~$N=8$) launches from \emph{cold wide} ($\mathrm{RMS}\ \gamma_{zz}=1.832\text{ rad}$ pre-projection). Energy metrics ($\ep, \ec, \esv$) and Eq.~\eqref{eq:decomp} terms ($\Delta e_{\mathrm{noise}}, \Delta\ec$) report $8$-seed means; boundary fractions and $\mathrm{RMS}\ \gamma_{zz}$ report $8$-seed medians. For $\Zonly$ runs, $\esv\equiv\ep$ identically because $\PZ$ commutes with $Z$ errors (indicated by dashes).}
\small
\begin{ruledtabular}
\begin{tabular}{lllcccccccc}
Ensemble ($N$, steps) & Noise & Group & $\ep$ & $\ec$ & $\esv$ & $\theta_-$ bnd & $\gamma$ bnd & $\mathrm{RMS}\ \gamma_{zz}$ & $\Delta e_{\mathrm{noise}}$ & $\Delta\ec$\\
 & & & (\%) & (\%) & (\%) & (\%) & (\%) & (rad) & (\%) & (\%)\\
\colrule
Narrow ($8, 2000$) & depol. & free & 4.902 & 0.058 & 1.652 & 0.0 & 0.0 & 0.225 & 4.844 & 0.051\\
 & depol. & soft $L_2$ & 4.893 & 0.059 & 1.663 & 0.0 & 0.0 & 0.117 & 4.834 & 0.036\\
 & depol. & sb only & 5.272 & 0.190 & 1.888 & 80.4 & 0.0 & 0.217 & 5.081 & 0.179\\
 & depol. & sb+ZZ (0.35) & 5.204 & 0.163 & 1.882 & 78.6 & 6.7 & 0.150 & 5.041 & 0.053\\
 & depol. & sb+ZZ (0.05) & 5.306 & 0.202 & 2.018 & 76.8 & 52.2 & 0.041 & 5.104 & 0.187\\
 & $\Zonly$ & free & 2.872 & 0.150 & --- & 0.0 & 0.0 & 0.413 & 2.722 & 0.143\\
 & $\Zonly$ & soft $L_2$ & 2.891 & 0.167 & --- & 0.0 & 0.0 & 0.261 & 2.724 & 0.144\\
 & $\Zonly$ & sb only & 3.418 & 0.483 & --- & 87.5 & 0.0 & 0.529 & 2.934 & 0.472\\
 & $\Zonly$ & sb+ZZ (0.35) & 3.592 & 0.431 & --- & 76.8 & 25.4 & 0.232 & 3.160 & 0.322\\
 & $\Zonly$ & sb+ZZ (0.05) & 4.273 & 0.644 & --- & 75.0 & 66.5 & 0.045 & 3.629 & 0.629\\
\hline
Wide ($8, 2000$, cw) & depol. & free (cw) & 8.296 & 0.236 & 2.727 & 0.0 & 0.0 & 2.087 & 8.060 & $-0.244$\\
 & depol. & soft $L_2$ (cw) & 9.497 & 0.378 & 3.235 & 0.0 & 0.0 & 1.444 & 9.118 & $-0.116$\\
 & depol. & proj.\ $|\gamma|\le 0.40$ & 5.208 & 0.088 & 1.738 & 0.0 & 6.7 & 0.180 & 5.120 & 0.072\\
 & $\Zonly$ & free (cw) & 3.707 & 0.106 & --- & 0.0 & 0.0 & 1.936 & 3.602 & $-0.375$\\
 & $\Zonly$ & soft $L_2$ (cw) & 3.615 & 0.169 & --- & 0.0 & 0.0 & 1.033 & 3.447 & $-0.326$\\
 & $\Zonly$ & proj.\ $|\gamma|\le 0.40$ & 3.418 & 0.080 & --- & 0.0 & 19.2 & 0.261 & 3.338 & 0.064\\
\hline
Narrow ($10, 1500$) & depol. & free & 5.884 & 0.128 & 2.317 & 0.0 & 0.0 & 0.208 & 5.756 & 0.105\\
 & depol. & sb only & 6.390 & 0.321 & 2.670 & 72.2 & 0.0 & 0.276 & 6.070 & 0.254\\
 & depol. & sb+ZZ (0.35) & 6.300 & 0.332 & 2.669 & 73.6 & 6.9 & 0.146 & 5.968 & 0.183\\
 & depol. & sb+ZZ (0.05) & 6.446 & 0.411 & 2.864 & 72.2 & 42.5 & 0.037 & 6.035 & 0.320\\
 & $\Zonly$ & free & 3.698 & 0.334 & --- & 0.0 & 0.0 & 0.359 & 3.364 & 0.311\\
 & $\Zonly$ & sb only & 4.415 & 0.950 & --- & 86.1 & 0.0 & 0.429 & 3.464 & 0.884\\
 & $\Zonly$ & sb+ZZ (0.35) & 5.206 & 1.641 & --- & 76.4 & 22.2 & 0.225 & 3.565 & 1.492\\
 & $\Zonly$ & sb+ZZ (0.05) & 5.580 & 1.520 & --- & 75.0 & 59.4 & 0.042 & 4.060 & 1.430\\
\end{tabular}
\end{ruledtabular}
\end{table*}

\begin{figure*}[t]
\centering
\includegraphics[width=0.96\textwidth]{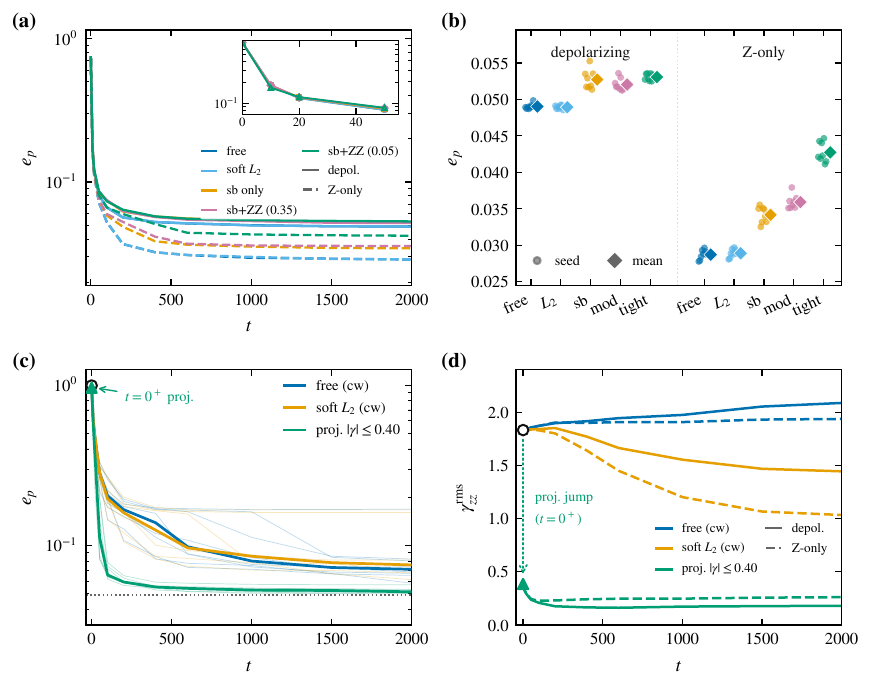}
\caption{\label{fig:stageD}Direct noisy optimization trajectories and initialization-dependent regularization under the Ideal-1q channel of Eq.~\eqref{eq:noise} ($N=8, L=4, K=200, p=10^{-3}$, $8$ seeds). (a)~Narrow ($N=8$) projected-Adam medians $\ep(t)$ (solid: depolarizing; dashed: $\Zonly$); inset zooms steps $t\le 60$ under depolarizing noise. (b)~Seed-paired final $\ep$ at $t=2000$ in Narrow ($N=8$) (circles: seeds; diamonds: means), confirming that \emph{free} and \emph{soft $L_2$} beat all $G_-$-clamped hard-box groups on $8/8$ seeds; abscissa labels abbreviate \emph{soft $L_2$} ($L_2$), \emph{sb only} (sb), \emph{sb+ZZ} ($0.35$) (mod), and \emph{sb+ZZ} ($0.05$) (tight). (c)~Wide ($N=8$) depolarizing trajectories $\ep(t)$ (bold: medians; faint: seeds) relative to the horizontal dotted Narrow ($N=8$) \emph{free} mean reference. Open symbols mark the shared pre-projection $t=0$ state; the green triangle marks the post-projection $t=0^+$ start of \emph{proj.}\ $|\gamma|\le 0.40$. (d)~Corresponding root-mean-square Ising-angle trajectories $\gamma_{zz}^{\mathrm{rms}}(t)$ (in rad) in Wide ($N=8$), showing basin trapping in \emph{free (cw)} versus projection-assisted relaxation.}
\end{figure*}

From narrow interior starts, closed-loop trajectories cleanly confirm the lesson of Sec.~\ref{sec:stageC}: as shown in Fig.~\ref{fig:stageD}(a,b) and Table~\ref{tab:stageD}, restricting $G_-$ is counterproductive. Tightly clipping $R_{zz}$ yields only a fleeting advantage over the first dozen steps (vanishing by $t=20$). At convergence, unconstrained \emph{free} optimization beats all three $G_-$-clamped boxes on every single seed ($8/8$) at both $N=8$ and $N=10$ under both depolarizing and $\Zonly$ noise, as documented in Appendix~\ref{app:supp}. At $N=8$, \emph{soft $L_2$} leaves $G_-$ open and likewise beats every $G_-$-clamped box on $8/8$ seeds, matching \emph{free} within $0.02\text{ pp}$ while nearly halving median $\mathrm{RMS}\ \gamma_{zz}$ ($0.117$ vs $0.225\text{ rad}$). Adding an $R_{zz}$ bound on top of clamped $G_-$ reflects the channel asymmetry of Eq.~\eqref{eq:rzz_spread}: under depolarizing noise, an intermediate $0.35$ bound slightly trims transverse spreading relative to \emph{sb only} before tight $0.05$ clipping degrades expressivity, whereas under $\Zonly$ noise, where $R_{zz}$ commutes with phase faults, tightening the Ising box degrades accuracy monotonically at both system sizes.

Launching closed-loop optimization from wide random initializations reveals a sharply different failure mode in Fig.~\ref{fig:stageD}(c,d). Under depolarizing noise, unconstrained \emph{free (cw)} fails to unwind its large initial Ising rotations over $2000$ steps---$\mathrm{RMS}\ \gamma_{zz}$ drifts even higher to $2.09\text{ rad}$---leaving a mean error of $8.30\%$ with stalled trajectories near $17\%$; weak \emph{soft $L_2$ (cw)} likewise leaves stalled seeds near $16\%$. Projecting only the Ising angles into $|\gamma|\le 0.40$ while leaving $G_-$ completely free (\emph{proj.}\ $|\gamma|\le 0.40$) rescues every seed ($8/8$), cutting mean depolarizing error to $5.21\%$ ($\mathrm{RMS}\ \gamma_{zz}=0.18\text{ rad}$, closely approaching narrow-initialized \emph{free}) and improving mean $\Zonly$ error as well ($3.42\%$ vs $3.71\%$). As highlighted at $t=0^+$ in Fig.~\ref{fig:stageD}(c,d), projection strongly modifies the initial parameters---collapsing $\mathrm{RMS}\ \gamma_{zz}$ from $1.83$ to $0.39\text{ rad}$---and subsequently guides optimization into the compact Ising regime, where over $93\%$ of Ising angles under depolarizing noise and $80.8\%$ under $\Zonly$ noise end strictly in the interior at convergence.

Comparing each converged noisy circuit $\boldsymbol{\theta}_p$ against its matched finite-budget noiseless control $\boldsymbol{\theta}_0$ launched from the same initial point clarifies why clamping $G_-$ hurts while Ising basin trapping stalls wide starts:
\begin{align}
e_p(\boldsymbol{\theta}_p) - e_{\mathrm{clean}}^{(0)}(\boldsymbol{\theta}_0)
={}& \underbrace{\bigl[e_p(\boldsymbol{\theta}_p) - e_{\mathrm{clean}}(\boldsymbol{\theta}_p)\bigr]}_{\Delta e_{\mathrm{noise}}} \nonumber\\
&+ \underbrace{\bigl[e_{\mathrm{clean}}(\boldsymbol{\theta}_p) - e_{\mathrm{clean}}^{(0)}(\boldsymbol{\theta}_0)\bigr]}_{\Delta e_{\mathrm{clean}}},
\label{eq:decomp}
\end{align}
where $\Delta e_{\mathrm{noise}}$ is the fault overhead at the noisy optimum and $\Delta\ec$ is the coherent-energy shift relative to the matched noiseless reference. In Narrow~$N=8$, nearly every $p=0$ control reaches $\ec^{(0)}<0.11\%$ (medians $<0.02\%$), confirming that the constrained boxes still contain low-energy states; clamping $G_-$ therefore penalizes noisy training by inflating both $\Delta e_{\mathrm{noise}}$ and $\Delta\ec$ across $N=8$ and $N=10$, as reported in Table~\ref{tab:stageD}. In Wide~$N=8$, by contrast, \emph{free (cw)} displays negative $\Delta\ec$ because noiseless Adam stalls in wide-angle traps, yet noise-assisted escape leaves the circuit saddled with the heavy fault cost ($\Delta e_{\mathrm{noise}}\approx 8.1\%$) of its large-angle Ising basin. For a fixed circuit graph, hardware resilience thus rests on keeping $R_{zz}$ compact and $G_-$ unobstructed. We now turn to circuit topology: when we add nonlocal $R_{zz}$ or $G_\pm$ links to reduce shallow-depth coherent error, how do the singlet limit $\dQ(\alpha_H)$, correlated two-qubit faults, and parallel gate scheduling set the operational boundary?

\section{Connectivity Scaling and Hardware Resource Boundaries}
\label{sec:stageE}

\subsection{Crossover scaling under independent and correlated faults}
\label{sec:stageE_fixedp}

Extending entangling connectivity trades lower shallow-depth coherent error~\cite{Sim2019} for higher two-qubit gate volume and fault exposure~\cite{Du2022,Wang2022,Cincio2021}. Freezing the representative breaking budget $\varepsilon=0.24$ on tuning seeds $0\text{--}4$ (with $\varepsilon=0.12$ as a cross-check), we evaluate all five topologies of Fig.~\ref{fig:framework}(b) at $N=8, L=2$ on held-out seeds $5\text{--}14$ across $\alpha_H\in\{0.5,1.0,1.5\}$, reporting the main benchmarks in Table~\ref{tab:stageE} and the intermediate Asym-1q results in Appendix Table~\ref{tab:asym}.

\begin{table*}[t]
\caption{\label{tab:stageE}Unified architectural metrics and crossover boundaries at $N=8, L=2$, $\alpha_H=1.5$, and $\varepsilon=0.24$ on held-out seeds $5\text{--}14$ ($10$-seed means across every column). Clean errors $\ec$, extensive susceptibilities $S$ with effective exposure-normalized sensitivity $S/C_a$ from Eq.~\eqref{eq:elambda}---where $C_a=K$ for Ideal-1q and $C_a=K_{2q}+rK_{1q}$ with $r=0.1$ for Corr-2q, while the intermediate Asym-1q benchmark appears in Appendix Table~\ref{tab:asym}---noisy errors at $p=10^{-3}$ ($\ep, \esv$), first-order predicted crossovers $p_\times^{\mathrm{pred}}$ from Eq.~\eqref{eq:pcross}, and measured sign-change brackets across $p\in[0, 10^{-3}]$, both evaluated relative to the NN baseline, are reported. Under Ideal-1q $\Zonly$, $\PZ$ commutes with all faults so $\Ssv\equiv S$ and $\esv\equiv\ep$ identically, indicated by dashes; the intensive $F_Z$ of Sec.~\ref{sec:stageE_resources} normalizes by $K|E_{\mathrm{clean}}|$ and differs from $S_Z/K$ only by $(1-\ec)^{-1}$. The slightly higher mean $\ec$ in Hybrid ($0.175\%$) than in Range3 ($0.157\%$) reflects finite-iteration L-BFGS-B convergence variance in the larger parameter space. Scheduled parallel depths are $(D_{\mathrm{pair}},D_{\mathrm{global}})=(12,10)$ for NN, $(16,10)$ for Range2, $(20,10)$ for Range3, $(22,10)$ for Hybrid, and $(42,30)$ for Complete.}
\small
\begin{ruledtabular}
\begin{tabular}{llcccccccc}
Noise model & Arch. & $K$ ($K_{2q}$) & $\ec$ & $S$ ($S/C_a$) & $\Ssv$ ($S_{\mathrm{sv}}^{\mathrm{corr}}$) & $\ep$ & $\esv$ & $p_\times^{\mathrm{pred}}$ & Bracket\\
 & & & (\%) & & & (\%) & (\%) & ($10^{-4}$) & ($10^{-4}$)\\
\colrule
Ideal-1q dep. & NN & 58 (42) & 0.548 & 21.3 (0.366) & 7.48 (0) & 2.651 & 1.336 & Baseline & Baseline\\
 & Range2 & 70 (54) & 0.226 & 27.7 (0.396) & 9.29 (0) & 2.959 & 1.216 & 4.97 & 5--10\\
 & Range3 & 80 (64) & 0.157 & 34.8 (0.435) & 10.74 (0) & 3.572 & 1.320 & 2.89 & 2--3\\
 & Hybrid & 100 (84) & 0.175 & 47.9 (0.479) & 12.94 (0) & 4.844 & 1.619 & 1.40 & 1--2\\
 & Complete & 184 (168) & 0.071 & 78.5 (0.427) & 18.76 (0) & 7.561 & 2.415 & 0.83 & 0.5--1\\
\hline
Ideal-1q $\Zonly$ & NN & 58 (42) & 0.548 & 22.4 (0.387) & --- & 2.761 & --- & Baseline & Baseline\\
 & Range2 & 70 (54) & 0.226 & 27.9 (0.398) & --- & 2.966 & --- & 5.93 & 5--10\\
 & Range3 & 80 (64) & 0.157 & 32.2 (0.403) & --- & 3.317 & --- & 3.99 & 3--5\\
 & Hybrid & 100 (84) & 0.175 & 38.8 (0.388) & --- & 3.966 & --- & 2.28 & 2--3\\
 & Complete & 184 (168) & 0.071 & 56.3 (0.306) & --- & 5.492 & --- & 1.41 & 1--2\\
\hline
Corr-2q & NN & 58 (42) & 0.548 & 17.4 (0.398) & 7.88 (4.59) & 2.271 & 1.351 & Baseline & Baseline\\
(raw / ver.) & Range2 & 70 (54) & 0.226 & 25.2 (0.453) & 11.56 (6.84) & 2.714 & 1.406 & 4.12 / 8.76 & 3--5 / 5--10\\
 & Range3 & 80 (64) & 0.157 & 32.9 (0.502) & 14.97 (9.16) & 3.393 & 1.688 & 2.52 / 5.52 & 2--3 / 5--10\\
 & Hybrid & 100 (84) & 0.175 & 49.6 (0.579) & 22.00 (14.37) & 5.007 & 2.434 & 1.16 / 2.65 & 1--2 / 2--3\\
 & Complete & 184 (168) & 0.071 & 94.5 (0.557) & 43.59 (31.18) & 9.039 & 4.625 & 0.62 / 1.34 & 0.5--1 / 1--2\\
\end{tabular}
\end{ruledtabular}
\end{table*}

\begin{figure*}[t]
\centering
\includegraphics[width=0.96\textwidth]{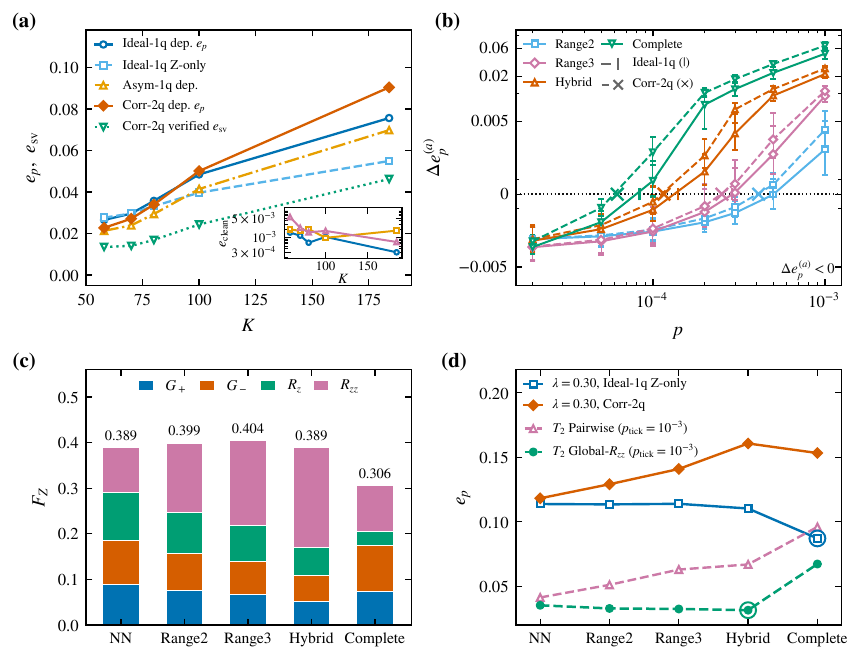}
\caption{\label{fig:stageE}Architectural boundaries, gate-family dephasing dilution, and resource normalizations ($N=8, L=2, \alpha_H=1.5, \varepsilon=0.24$, held-out seeds $5\text{--}14$ means). (a)~Fixed per-gate error $p=10^{-3}$ versus $K$ across Ideal-1q, Asym-1q, and Corr-2q (raw $\ep$ and verified $\esv$); inset shows $\ec(K)$ for $\alpha_H=0.5$ (blue circles), $1.0$ (orange squares), and $1.5$ (purple triangles). (b)~Paired difference $\Delta e_p^{(a)}=e_p^{(a)}-e_p^{(\mathrm{NN})}$ (dimensionless fractions on a symmetric-logarithmic symlog ordinate, $95\%$ paired bootstrap intervals, where $\Delta e_p^{(a)}<0$ indicates that nonlocal connectivity outperforms NN) versus $p$ for Ideal-1q (solid) and Corr-2q (dashed), with vertical ticks ($|$) and crosses ($\times$) on $\Delta e_p^{(a)}=0$ marking first-order predictions $p_\times^{(a)}$ from Eq.~\eqref{eq:pcross} for Ideal-1q and Corr-2q, respectively. (c)~Gate-family decomposition of intensive pure-dephasing cost $F_Z=\sum_f w_f F_Z^{(f)}$, showing within-family reduction in Complete, where within-family softening accounts for $90\%\text{--}98\%$ of the gain and lowers $F_Z^{(G_+)}$ to $0.240$. (d)~Resource-model comparison at fixed fault exposure $\lambda=0.30$ (Ideal-1q $\Zonly$ vs Corr-2q) and $T_2$-limited parallel depth ($p_{\mathrm{tick}}=10^{-3}$, Pairwise vs optimistic Global-$R_{zz}$); open circles highlight the optimal topologies under fixed-$\lambda$ Ideal-1q $\Zonly$ (Complete) and $T_2$ Global-$R_{zz}$ (Hybrid).}
\end{figure*}

Expanding the noisy error to first order in per-gate error rate $p$,
\begin{equation}
e_p^{(a)} = \ec^{(a)} + p S_a + \mathcal{O}(p^2),
\label{eq:firstorder}
\end{equation}
pits the coherent gain relative to nearest-neighbor circuits, $\Delta\ec^{(a)}=\ec^{(\mathrm{NN})}-\ec^{(a)}$, against the added susceptibility $\Delta S_a = S_a - S_{\mathrm{NN}}$. At $\alpha_H=1.5$, adding nonlocal links cuts noiseless error nearly eightfold from NN ($0.548\%$) to Complete ($0.071\%$). At $p=10^{-3}$, however, Fig.~\ref{fig:stageE}(a) shows that the extensive penalty $pS_a$ completely overturns this hierarchy across every unverified channel and under parity-verified Corr-2q noise, leaving NN lowest; only under single-qubit parity verification (Ideal-1q and Asym-1q) does short-range Range2 keep a slight edge over NN, an advantage that correlated two-qubit faults erase. Equating Eq.~\eqref{eq:firstorder} to NN yields a fit-free first-order crossover scale,
\begin{equation}
p_\times^{(a)} \approx \frac{\ec^{(\mathrm{NN})}-\ec^{(a)}}{S_a - S_{\mathrm{NN}}} = \frac{\Delta\ec^{(a)}}{\Delta S_a}.
\label{eq:pcross}
\end{equation}

Down to $p=2\times 10^{-5}$, Eq.~\eqref{eq:pcross} accurately predicts every observed crossover without fitting, as shown in Fig.~\ref{fig:stageE}(b) and Table~\ref{tab:stageE}. Under Ideal-1q depolarizing noise, $p_\times^{(a)}$ decreases monotonically with connectivity from $4.97\times 10^{-4}$ in Range2 to $0.83\times 10^{-4}$ in Complete, consistent with the measured sign-change brackets (with Range2 sitting within $1\%$ of the $5\times 10^{-4}$ grid boundary and the same ordering preserved at $\varepsilon=0.12$). Moreover, approaching the collective-spin singlet limit of Sec.~\ref{sec:model} is accompanied by smaller coherent gains and narrower operating windows: lowering $\alpha_H$ from $1.5$ to $0.5$ shrinks $\ec^{(\mathrm{NN})}$ from $0.548\%$ to $0.152\%$ and compresses every nonlocal Ideal-1q depolarizing threshold below $10^{-4}$.

Comparing Tables~\ref{tab:stageE} and~\ref{tab:asym} separates gate-error asymmetry from correlated two-qubit faults and reveals two opposite trends. Suppressing single-qubit noise alone (Asym-1q, $p_{1q}=0.1p$) lowers NN's susceptibility by $25\%$ but Complete's by only $8\%$, because two-qubit gates make up $91.3\%$ of Complete versus $72.4\%$ of NN; in absolute terms $\Delta S_a$ narrows slightly, modestly widening the raw crossover windows. Turning on $15$-Pauli correlated faults (Corr-2q) reverses this shift: Complete's raw susceptibility climbs to $94.5$, contracting every raw crossover window below both Ideal-1q and Asym-1q (down to $4.12\times 10^{-4}$ for Range2 and $0.62\times 10^{-4}$ for Complete). Even more importantly, correlated faults severely erode parity mitigation on dense graphs. Under Asym-1q, filtering single-qubit transverse errors lifts Complete's verified crossover to $4.16\times 10^{-4}$. Under Corr-2q, parity-transparent double-transverse faults $\{XX,XY,YX,YY\}$ contribute $71.5\%$ of $\Ssv$ on Complete, more than doubling its $p=10^{-3}$ verified error ($2.19\%\to 4.63\%$), pulling its verified crossover back to $1.34\times 10^{-4}$, and restoring NN as the verified optimum at $p=10^{-3}$.

\subsection{Dephasing dilution and parallel-depth scheduling}
\label{sec:stageE_resources}

Comparing architectures at equal per-gate error $p$ conflates circuit size with per-fault sensitivity. To disentangle the two, we evaluate two complementary resource normalizations: a diagnostic fixed fault-exposure scale $\lambda=C_a p$ (with $C_a=K_a$ for Ideal-1q and $C_a=K_{2q,a}+rK_{1q,a}$ for asymmetric models), which writes Eq.~\eqref{eq:firstorder} as
\begin{equation}
e_{\lambda/C_a}^{(a)}=\ec^{(a)}+\lambda\frac{S_a}{C_a}+\mathcal{O}(\lambda^2),
\label{eq:elambda}
\end{equation}
and a $T_2$-limited parallel-depth dephasing model where each two-qubit parallel tick of duration $\tau$ applies local dephasing $p_{\mathrm{tick}}=(1-e^{-\tau/T_2})/2$ to all $N$ qubits. For parallel scheduling, we contrast distance-stratified Pairwise execution against an optimistic Global-$R_{zz}$ benchmark in which each commuting Ising layer executes in a single collective tick---representing programmable collective Ising pulses explored on trapped-ion hardware~\cite{Grzesiak2020,Lu2025} while neglecting pulse overhead for arbitrary weights $\gamma_{jk}$, with full scheduling details given in Appendix~\ref{app:gates}. Holding $\lambda$ fixed across $K_{\mathrm{comp}}=184$ and $K_{\mathrm{NN}}=58$ is purely an intensive efficiency diagnostic---matching exposure on hardware would demand a $3.17\times$ lower physical gate error---yet it exposes a clear physical mechanism.

\begin{table*}[t]
\caption{\label{tab:resources}Per-fault efficiency, $T_2$-limited parallel-depth dephasing, and gate-family sensitivity breakdown at $N=8, L=2, \alpha_H=1.5, \varepsilon=0.24$ (held-out seeds $5\text{--}14$ means). Top: noisy errors $\ep$ (\%) at fixed fault exposure $\lambda=0.30$ (Ideal-1q $\Zonly$, Corr-2q raw and verified $\esv$) and under $T_2$-limited dephasing at $p_{\mathrm{tick}}=10^{-3}$, comparing Pairwise execution under the optimal finite-range edge coloring of Appendix~\ref{app:gates} against Global-$R_{zz}$ scheduling. Bottom: gate-family fractions $w_f$, within-family dephasing sensitivities $F_Z^{(f)}$, and angle amplitudes $\mathrm{RMS}\ \theta_f$ (in rad) for NN, Hybrid, and Complete.}
\small
\begin{ruledtabular}
\begin{tabular}{lccccc}
Resource benchmark & NN & Range2 & Range3 & Hybrid & Complete\\
\colrule
Fixed $\lambda=0.30$, Ideal-1q $\Zonly$ $\ep$ (\%) & 11.38 & 11.35 & 11.39 & 11.03 & 8.71\\
Fixed $\lambda=0.30$, Corr-2q raw $\ep$ (\%) & 11.82 & 12.91 & 14.09 & 16.07 & 15.33\\
Fixed $\lambda=0.30$, Corr-2q ver.\ $\esv$ (\%) & 6.61 & 7.10 & 7.66 & 8.55 & 8.36\\
$T_2$ Pairwise ($p_{\mathrm{tick}}=10^{-3}$) $\ep$ (\%) & 4.13 & 5.11 & 6.29 & 6.69 & 9.59\\
$T_2$ Global-$R_{zz}$ ($p_{\mathrm{tick}}=10^{-3}$) $\ep$ (\%) & 3.52 & 3.28 & 3.23 & 3.14 & 6.72\\
\hline
\multicolumn{6}{l}{\emph{Gate-family dephasing} ($F_Z = \sum_f w_f F_Z^{(f)}$: $w_f / F_Z^{(f)} / \mathrm{RMS}\ \theta_f$)}\\
\hline
$G_+$ family & 0.241/0.368/1.16 & --- & --- & 0.140/0.370/0.82 & 0.304/0.240/0.43\\
$G_-$ family & 0.241/0.399/0.17 & --- & --- & 0.140/0.400/0.18 & 0.304/0.336/0.12\\
$R_z$ family & 0.276/0.381/1.56 & --- & --- & 0.160/0.381/1.28 & 0.087/0.335/0.93\\
$R_{zz}$ family & 0.241/0.408/1.23 & --- & --- & 0.560/0.393/0.70 & 0.304/0.335/0.48\\
\end{tabular}
\end{ruledtabular}
\end{table*}

Under fixed-$\lambda$ pure dephasing (Ideal-1q $\Zonly$), Fig.~\ref{fig:stageE}(c,d) and Table~\ref{tab:resources} reveal a reversal in favor of full connectivity: Complete reaches the lowest intensive dephasing cost ($F_Z=0.306$ versus $0.389\text{--}0.404$ across all sparser layouts, a pattern that persists across $\alpha_H$ and $\varepsilon=0.12$). Decomposing the difference between Complete and any sparser topology $a$ into within-family softening versus gate-composition shift,
\begin{align}
F_Z^{\mathrm{comp}} - F_Z^{(a)} ={}& \sum_f \bar{w}_f\,\bigl(F_Z^{(f,\mathrm{comp})}-F_Z^{(f,a)}\bigr) \nonumber\\
&+ \sum_f \bigl(w_f^{\mathrm{comp}}-w_f^{(a)}\bigr)\,\bar{F}_Z^{(f)},
\label{eq:within_comp}
\end{align}
where $\bar{w}_f$ and $\bar{F}_Z^{(f)}$ are pairwise averages, establishes that $90\%\text{--}98\%$ of the gain stems from \emph{within-family} softening rather than changing gate proportions. All four gate families soften in Complete---most strongly $G_+$ ($F_Z^{(G_+)}=0.240$)---because all-to-all links dilute per-gate rotation angles ($\mathrm{RMS}\ \theta_+$ drops by roughly half or more, and $\mathrm{RMS}\ \gamma_{zz}$ falls alongside it). Layer-resolved adjoint analysis explains why even the diagonal $R_{zz}$ family softens when Hybrid and Complete achieve similarly low energies ($\ec<0.18\%$): in the final layer ($\ell=2$), where phase faults probe the converged output directly, $F_Z^{(2,R_{zz})}$ is virtually identical in Hybrid ($0.431$) and Complete ($0.432$). The entire reduction arises in layer $1$, where diluted rotation angles are consistent with keeping the intermediate state less rotated away from the initial $Z$-eigenstate N\'eel configuration and weakening how layer-$1$ phase faults propagate through the gentler layer-$2$ $G_\pm$ blocks. Once correlated two-qubit faults are turned on at $\lambda=0.30$, however, this dephasing dilution is overwhelmed: Complete again trails NN (both raw and verified) because its $91.3\%$ two-qubit fraction amplifies transverse spreading and parity-transparent faults.

Under $T_2$-limited parallel circuit depth, as shown in Fig.~\ref{fig:stageE}(d) and Table~\ref{tab:resources}, gate scheduling cleanly decides the optimal topology. With optimal finite-range edge coloring under Pairwise execution, parallel depth grows monotonically with range from $D_{\mathrm{pair}}=12$ (NN) to $42$ (Complete). At elevated tick noise ($p_{\mathrm{tick}}=10^{-3}$), dephasing error rises strictly with depth from $4.13\%$ in NN to $9.59\%$ in Complete, keeping NN ahead until Range2 overtakes it at low tick noise ($p_{\mathrm{tick}}=10^{-4}$). Under collective Global-$R_{zz}$ scheduling, by contrast, extending $R_{zz}$ while keeping $G_\pm$ nearest-neighbor preserves NN's minimal depth ($D_{\mathrm{global}}=10$) without incurring Complete's threefold penalty ($D_{\mathrm{global}}=30$). Constant-depth nonlocal-$R_{zz}$ layouts (Hybrid and Range3) therefore outperform both NN and Complete across every tested $p_{\mathrm{tick}}$ and $\alpha_H$, with Hybrid attaining the lowest error at $p_{\mathrm{tick}}=10^{-3}$ ($3.14\%$ vs $3.52\%$ for NN at $\alpha_H=1.5$, and $2.88\%$ vs $3.08\%$ at $\alpha_H=0.5$).

\section{Discussion and Conclusion}
\label{sec:discussion}

We set out to ask whether minimizing hardware error in a symmetry-breaking variational eigensolver requires pinching the symmetry-breaking budget $\varepsilon$ to the smallest value capable of closing the reachability deficit $\dQ$. Across noiseless pretraining, closed-loop noisy optimization, and connectivity scaling, our results answer in the negative. Once explicit pairing at finite $\alpha_H$ moves the ground state away from the all-to-all collective-spin singlet manifold, the pair-flip channel $G_-$ shifts from a superfluous catalyst that should be eliminated in $\mathrm{SU}(2)$-symmetric models~\cite{Shen2026} to an essential variational resource. Under hardware noise, accuracy is governed not by minimizing $\varepsilon$, but by how variational effort is divided between $G_-$ and the conserving Ising channel $R_{zz}$, together with the structure of two-qubit faults. Keeping $G_-$ active relieves large-angle $R_{zz}$ rotations that otherwise spread single-qubit transverse errors into weight-two Pauli strings, while correlated two-qubit depolarizing noise injects parity-transparent double-transverse faults that bypass $\PZ$ postselection and concentrate vulnerability in two-qubit gate exposure rather than the amplitude of $G_-$.

This channel trade-off unifies how initialization and regularization behave across open-loop and closed-loop workflows. During noiseless pretraining, keeping $\varepsilon$ small along a warm-started continuation path forces early variational compensation onto $R_{zz}$ and traps the subsequent trajectory in a large-angle Ising regime with elevated depolarizing sensitivity. Independent narrow initialization avoids this trap through channel substitution, trading active $G_-$ rotations for gentler Ising phases so that circuits at larger breaking budgets achieve lower raw and parity-verified deployment errors. Direct noisy optimization reinforces the same picture dynamically. From narrow starts near the identity, unconstrained optimization consistently outperforms hard boxes that clamp $G_-$, while weak $L_2$ Ising regularization preserves that accuracy with more compact $R_{zz}$ angles. From wide random starts, however, noisy gradients alone fail to unwind large initial Ising phases, and moderate projection restricted to $R_{zz}$ improves convergence into the compact Ising regime while leaving $G_-$ unconstrained. Noise resilience therefore hinges on controlling the Ising basin rather than constraining the symmetry-breaking amplitude.

Extending the circuit graph shows that the payoff of nonlocal connectivity is jointly shaped by many-body ground-state structure, correlated errors, and parallel execution depth. Because longer-range spin couplings pull the target state back toward the collective-spin singlet manifold, decreasing $\alpha_H$ compresses the coherent advantage available to nonlocal gates and narrows their low-noise operating window. Correlated two-qubit faults tighten this window further and disproportionately erode parity postselection on dense graphs, where parity-transparent faults dominate the verified response. Within the shallow-depth spin-chain ensembles studied here, these competing scales separate two practical hardware regimes. On Pairwise-scheduled superconducting processors dominated by depolarizing and correlated two-qubit faults, sparse nearest-neighbor circuits remain preferable unless two-qubit error rates fall to the $p\lesssim 4\times 10^{-4}$ scale, and narrow-initialized closed-loop training should leave $G_-$ unclamped. Conversely, on trapped-ion or dephasing-dominated platforms capable of collective Ising execution~\cite{Grzesiak2020,Lu2025}, constant-depth nonlocal-$R_{zz}$ layouts such as Hybrid capture long-range expressivity without paying Pairwise depth overhead, while independent narrow pretraining near $\varepsilon\approx 0.4$ avoids the large-angle Ising trapping induced by sequential continuation.

Our exact state-vector, density-matrix, and adjoint analyses address chain lengths up to $N=10$ without finite-shot sampling fluctuations~\cite{Sweke2020,Kuebler2020,Gonthier2022} or native compilation overhead~\cite{Murali2019}. For electronic-structure Hamiltonians, low-rank measurement groupings can reduce the cost of estimating the energy while also enabling symmetry postselection~\cite{Huggins2021}. Extending this channel-resolved response framework to larger systems via tensor-network simulations or Pauli-propagation methods~\cite{Rudolph2026}, alongside surrogate-model optimizers that reuse sampled energy estimates~\cite{Sung2020} and pulse-level crosstalk models, provides a clear path to test how these channel trade-offs and architectural boundaries scale toward larger variational quantum simulations.

\begin{acknowledgments}
This work is supported by the National Natural Science Foundation of China (Grant No.~11975175). The authors have no conflicts to disclose.
\end{acknowledgments}

\section*{Data availability}

The curated datasets, production configuration files, verification scripts, and simulation source code supporting this study are openly available on Zenodo~\cite{Shen2026a}.

\appendix
\section{Gate conventions and parallel circuit depths}
\label{app:gates}

The two-qubit generators are $G_\pm=(XX\pm YY)/2$, with $R_z(\zeta)=e^{-i\zeta Z/2}$ and $R_{zz}(\gamma)=e^{-i\gamma ZZ/2}$. Each layer applies unshared parameters in the order $G_+\to R_z\to G_-\to R_{zz}$, with the rightmost factor acting first in Eq.~\eqref{eq:layer}. For even $N\ge 4$ sites and $L$ layers, total gate counts $K=K_{1q}+K_{2q}$ (with $K_{1q}=LN$ single-qubit $R_z$ gates) are
\begin{align}
K_{\mathrm{NN}}&=L\bigl[3(N-1)+N\bigr],\\
K_{\mathrm{hyb}}&=L\left[2(N-1)+\frac{N(N-1)}{2}+N\right],\\
K_{\mathrm{comp}}&=L\left[\frac{3N(N-1)}{2}+N\right],
\end{align}
with Range2 and Range3 restricting $R_{zz}$ to graph distances $d\le 2$ and $d\le 3$, respectively ($K_{2q}^{\mathrm{R2}}=L(4N-5)$, $K_{2q}^{\mathrm{R3}}=L(5N-8)$ for $N\ge 4$).

Under standard Pairwise execution with zero-duration virtual $R_z$ gates, each nearest-neighbor $G_+$ or $G_-$ block executes in $2$ non-overlapping ticks (even then odd bonds). For finite-range Ising blocks of maximum interaction distance $d_{\max}$, the distance-$d$ edge set $\{(j, j+d): 0\le j < N-d\}$ partitions into vertex-disjoint paths that color into $1$ tick if $N\le 2d$ and $2$ ticks if $N > 2d$ (by the parity of $\lfloor j/d\rfloor$). For $N=8$, distance-$1$ uses $2$ ticks (even/odd bonds), distance-$2$ uses $2$ ticks ($\{(0,2),(1,3),(4,6),(5,7)\}$ and $\{(2,4),(3,5)\}$), and distance-$3$ uses $2$ ticks ($\{(0,3),(1,4),(2,5)\}$ and $\{(3,6),(4,7)\}$). Because all $R_{zz}$ gates within a layer mutually commute and commute with local $Z_q$ dephasing, distance-stratified optimal edge coloring leaves the unitary and gate-local pure-dephasing channels identical while achieving the chromatic-index optimum of $2d_{\max}$ ticks for any range-$d_{\max}$ $R_{zz}$ block with $N>2d_{\max}$---an $\mathcal{O}(1)$ depth independent of $N$, eliminating the empty slots of a distance-filtered $K_N$ round-robin schedule (which would inflate Range2 and Range3 to $N-1$ ticks). By contrast, all-to-all two-qubit blocks in Hybrid and Complete use $N-1$ round-robin ticks. Counting non-overlapping two-qubit ticks per layer yields the exact Pairwise parallel depths
\begin{align}
D_{\mathrm{pair}}^{\mathrm{NN}} &= 6L, &
D_{\mathrm{pair}}^{\mathrm{R2}} &= 8L \ (N\ge 6), \label{eq:Dpair_NN_R2}\\
D_{\mathrm{pair}}^{\mathrm{R3}} &= 10L \ (N\ge 8), &
D_{\mathrm{pair}}^{\mathrm{hyb}} &= L(N+3), \label{eq:Dpair_R3_hyb}\\
D_{\mathrm{pair}}^{\mathrm{comp}} &= 3L(N-1), \label{eq:Dpair_comp}
\end{align}
and, under collective Global-$R_{zz}$ execution,
\begin{align}
D_{\mathrm{global}}^{(a)} &= 5L \quad (a\in\{\mathrm{NN},\mathrm{R2},\mathrm{R3},\mathrm{hyb}\}), \label{eq:Dglobal_const}\\
D_{\mathrm{global}}^{\mathrm{comp}} &= L(2N-1), \label{eq:Dglobal_comp}
\end{align}
with boundary edge cases $D_{\mathrm{pair}}^{\mathrm{R2}}(N=4)=7L$ and $D_{\mathrm{pair}}^{\mathrm{R3}}(N=4,6)=7L,9L$ (at $N=4$, Range3 coincides with the all-to-all Hybrid $K_4$ graph, whose $3$-tick round-robin $R_{zz}$ coloring pairs $(0,3)$ with $(1,2)$ to save one tick relative to naive distance stratification). At $N=8, L=2$, gate counts and depths $(K, K_{2q}, D_{\mathrm{pair}}, D_{\mathrm{global}})$ are $(58,42,12,10)$ for NN, $(70,54,16,10)$ for Range2, $(80,64,20,10)$ for Range3, $(100,84,22,10)$ for Hybrid, and $(184,168,42,30)$ for Complete. The larger Hybrid circuits have $(150,126,33,15)$ at $N=8, L=3$, $(200,168,44,20)$ at $N=8, L=4$, and $(292,252,52,20)$ at $N=10, L=4$.

\section{Numerical protocols and simulation ensembles}
\label{app:numerics}

All simulations use double-precision complex arithmetic in JAX with exact state-vector, density-matrix ($16$-gate gradient rematerialization at $N=10$), and reverse-mode adjoint evaluations~\cite{Baydin2018,Jones2020}, with exact diagonalization supplying $\Eg$, $\EQ$, and sector weights $P(m)$. Noiseless pretraining employs L-BFGS-B (up to $600$ iterations, $\mathrm{ftol}=10^{-10}$, $\mathrm{gtol}=10^{-7}$). Direct noisy optimization uses projected Adam~\cite{Kingma2015} ($\alpha_{\mathrm{lr}}=0.03$) with full optimizer-state checkpointing.

In Sec.~\ref{sec:stageC}, narrow initializations (\emph{continuation} and \emph{cold matched}) sample $\zeta_j^{(\ell)}=(-1)^j\pi/4+\mathcal{N}(0,0.25^2)$, $\theta_{-,jk}^{(\ell)}\sim\mathcal{U}[-\min(\varepsilon,0.04),\min(\varepsilon,0.04)]$, and $\theta_{+,jk}^{(\ell)},\gamma_{jk}^{(\ell)}\sim\mathcal{U}[-0.5,0.5]$, whereas \emph{cold wide} draws $\theta_{-,jk}^{(\ell)}\sim\mathcal{U}[-\varepsilon,\varepsilon]$ and all remaining angles uniformly from $[-\pi,\pi]$. At each step of the unified $12$-point monotone grid, \emph{continuation} evaluates both a direct warm-start from the preceding budget's selected checkpoint and a kicked branch adding $\mathcal{U}[-\min(0.03,\varepsilon),\min(0.03,\varepsilon)]$ to $G_-$ angles (clipped to $[-\varepsilon,\varepsilon]$). In Sec.~\ref{sec:stageD}, narrow-interior ensembles (Narrow~$N=8$ and Narrow~$N=10$) draw identical $t=0$ parameters across all groups with $\theta_{-,jk}^{(\ell)},\gamma_{jk}^{(\ell)}\sim\mathcal{U}[-0.04,0.04]$, guaranteeing $0\%$ initial boundary pinning, and the \emph{free} baseline optimizes without parameter bounds; wide-initialization runs (Wide~$N=8$) launch from \emph{cold wide} ($\varepsilon=\pi/2$). Note that in Narrow~$N=8$, a single $p=0$ seed (seed~$6$) in \emph{sb+ZZ} ($0.35$) reached $\ec^{(0)}=0.69\%$, causing that group's mean $\Delta\ec=0.053\%$ in Table~\ref{tab:stageD} to sit below its median $0.130\%$. In Sec.~\ref{sec:stageE}, seeds $0\text{--}4$ served as the tuning split used to select the representative breaking budget $\varepsilon=0.24$ (retaining $\varepsilon=0.12$ as a cross-check), while held-out seeds $5\text{--}14$ generate every table entry, crossover, $95\%$ paired-seed bootstrap interval ($2000$ resamples), fixed-$\lambda$, and $T_2$-depth comparison.

\section{Supplementary scaling and verification benchmarks}
\label{app:supp}
\setcounter{figure}{0}
\renewcommand{\thefigure}{C\arabic{figure}}
\renewcommand{\theHfigure}{C\arabic{figure}}
\setcounter{table}{0}
\renewcommand{\thetable}{C\arabic{table}}
\renewcommand{\theHtable}{C\arabic{table}}

\begin{table*}[t]
\caption{\label{tab:asym}Architectural metrics and crossover boundaries under gate-error asymmetry (Asym-1q dep., $p_{1q}=0.1p$) at $N=8, L=2$, $\alpha_H=1.5$, and $\varepsilon=0.24$ (held-out seeds $5\text{--}14$ means). Columns follow Table~\ref{tab:stageE} with $C_a=K_{2q}+rK_{1q}$ ($r=0.1$), with crossover predictions and brackets evaluated relative to the NN baseline. With parity verification, Complete achieves a first-order crossover of $p_{\times,\mathrm{sv}}^{\mathrm{pred}}=4.16\times 10^{-4}$ (bracket $3\text{--}5\times 10^{-4}$), and Range2 retains the lowest $p=10^{-3}$ verified error ($\esv=1.006\%$).}
\small
\begin{ruledtabular}
\begin{tabular}{llcccccccc}
Noise model & Arch. & $K$ ($K_{2q}$) & $\ec$ & $S$ ($S/C_a$) & $\Ssv$ ($S_{\mathrm{sv}}^{\mathrm{corr}}$) & $\ep$ & $\esv$ & $p_\times^{\mathrm{pred}}$ & Bracket\\
 & & & (\%) & & & (\%) & (\%) & ($10^{-4}$) & ($10^{-4}$)\\
\colrule
Asym-1q dep. & NN & 58 (42) & 0.548 & 15.9 (0.365) & 5.66 (0) & 2.126 & 1.136 & Baseline & Baseline\\
 & Range2 & 70 (54) & 0.226 & 21.9 (0.394) & 7.42 (0) & 2.391 & 1.006 & 5.37 & 5--10\\
 & Range3 & 80 (64) & 0.157 & 28.2 (0.430) & 8.85 (0) & 2.936 & 1.101 & 3.18 & 3--5\\
 & Hybrid & 100 (84) & 0.175 & 40.5 (0.474) & 11.11 (0) & 4.141 & 1.396 & 1.52 & 1--2\\
 & Complete & 184 (168) & 0.071 & 72.1 (0.425) & 17.16 (0) & 6.978 & 2.185 & 0.85 & 0.5--1\\
\end{tabular}
\end{ruledtabular}
\end{table*}

\begin{figure*}[t]
\centering
\includegraphics[width=0.96\textwidth]{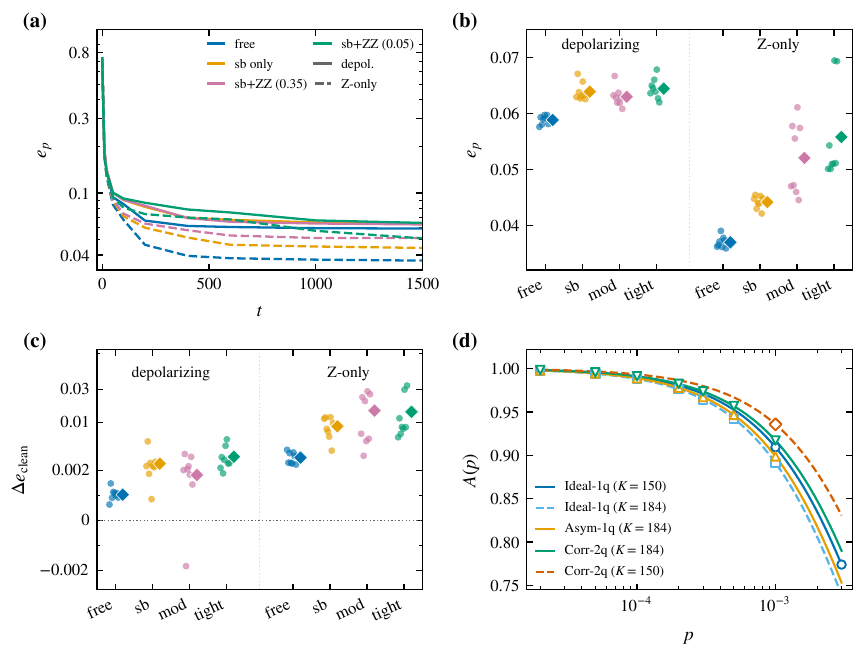}
\caption{\label{fig:app_n10_A}Supplementary $N=10$ closed-loop scaling and all-order acceptance verification. (a)~Projected-Adam trajectories $\ep(t)$ for $N=10, L=4$ ($K=292, p=10^{-3}$, $8$ seeds, $1500$ steps) across Ideal-1q depolarizing (solid) and $\Zonly$ (dashed) noise from Eq.~\eqref{eq:noise}. (b)~Seed-paired final $\ep$ at $t=1500$ (circles: seeds; diamonds: means), confirming \emph{free} outperforms all $G_-$-clamped hard-box groups on $8/8$ seeds in both channels; abscissa labels abbreviate \emph{sb only} (sb), \emph{sb+ZZ} ($0.35$) (mod), and \emph{sb+ZZ} ($0.05$) (tight). (c)~Corresponding coherent-energy shift $\Delta\ec$ from Eq.~\eqref{eq:decomp} relative to matched $p=0$ controls, plotted on a symmetric-logarithmic (symlog) ordinate so all $8$ seeds per group appear, including one negative outlier ($-0.18\%$) in \emph{sb+ZZ} ($0.35$) depolarizing where the $p=0$ control stopped at a higher local minimum. (d)~All-order parity-verification acceptance $A(p)$ comparing exact analytic expressions from Eq.~\eqref{eq:A_2q} and $A_{\mathrm{1q}}$ with density-matrix simulations across Ideal-1q, Asym-1q, and Corr-2q at $K=150$ and $K=184$ (curves and markers, respectively), agreeing to $\max |A - A_{\mathrm{exact}}| < 1.6\times 10^{-14}$ across all tested points.}
\end{figure*}

Figure~\ref{fig:app_n10_A}(a--c) summarizes the $N=10, L=4$ ($K=292$, $1500$ steps, $8$ seeds) narrow-interior closed-loop noisy optimization ensemble across depolarizing and $\Zonly$ noise, corroborating the $N=8$ ordering and matched-$p=0$ decomposition of Sec.~\ref{sec:stageD} without exception ($8/8$ seeds, with mean $\Zonly$ errors escalating monotonically as $3.698\% < 4.415\% < 5.206\% < 5.580\%$ across \emph{free}, \emph{sb only}, \emph{sb+ZZ}~$0.35$, and \emph{sb+ZZ}~$0.05$). Table~\ref{tab:asym} supplies the full Asym-1q ($p_{1q}=0.1p$) connectivity benchmark discussed in Sec.~\ref{sec:stageE_fixedp}. Figure~\ref{fig:app_n10_A}(d) confirms that the generalized all-order parity-verification acceptance formula of Eq.~\eqref{eq:A_2q} reproduces exact density-matrix simulations to machine precision ($<1.6\times 10^{-14}$) across Ideal-1q, Asym-1q, and Corr-2q noise models.

\clearpage
\bibliography{references.bib}

\end{document}